\documentclass[aps,pre,twocolumn,superscriptaddress,nofootinbib,amsmath,amssymb,floatfix]{revtex4-2}

\usepackage{graphicx}
\usepackage{dcolumn}
\usepackage{bm}
\usepackage{xcolor}
\usepackage[colorlinks=true,linkcolor=blue!50!black,citecolor=blue!50!black,urlcolor=blue!50!black]{hyperref}

\newcommand{\rr}{\mathbf{r}}
\newcommand{\kk}{\mathbf{k}}
\newcommand{\avg}[1]{\langle #1\rangle}
\newcommand{\cA}{\mathcal{A}}
\newcommand{\cB}{\mathcal{B}}

\begin{document}

\title{Delayed nonlocal competition turns vegetation patterns into an excitable medium}
\author{F. Dimatz}
\affiliation{Universidad Nacional del Sur, Bah\'{\i}a Blanca, Buenos Aires, Argentina}
\author{M. N. Kuperman}
 \affiliation{FiEstIn, Gerencia de F\'{\i}sica, Centro At{\'o}mico Bariloche}
 \affiliation{Instituto Balseiro, Universidad Nacional de Cuyo}
 \affiliation{Consejo Nacional de Investigaciones Cient\'{\i}ficas y T\'ecnicas, 8400 S. C. de Bariloche, Argentina}

\date{\today}

\begin{abstract}
We study a vegetation model with a strong Allee effect and nonlocal competition in which the competitive pressure acts through a slow inhibitor that follows the biomass in its neighborhood with an exponential memory. The memory does not change the stationary states or the Turing instability, and it destabilizes the uniform state through a Hopf bifurcation at zero wavenumber when the memory time exceeds the inverse of the local activation, which for our parameters amounts to between one and a half and two and a half mean plant lifetimes. The saturated patterns lose their stability close to this value, at a threshold that we obtain by linearizing the dynamics about the pattern, and beyond it they breathe, go through a crisis and become disordered. For longer memories bare soil becomes an excitable state, in which vegetation invades as a narrow pulse that leaves bare soil behind, and in two dimensions these pulses form traveling arcs and spirals. These waves persist when a local and instantaneous competition bounds the growth of the biomass. When the memory varies in space, stationary patterns and spirals occupy neighboring regions of the same domain. With a discrete delay of comparable length and a bounded growth, the medium also supports excitable waves, but the saturated pattern collapses as a whole instead of breaking into them, so at similar memory times the form of the memory changes the outcome. The memory thus turns the competition that selects stationary patterns into the inhibition that sustains a propagating excitation.
\end{abstract}

\maketitle

\section{Introduction}\label{sec:intro}

Vegetation in arid and semiarid regions often organizes in regular patterns of spots, labyrinths and gaps, and the usual explanation is a finite-wavelength instability in which short-range facilitation acts as an activator and long-range competition for water acts as an inhibitor \cite{klausmeier1999,vonhardenberg2001,rietkerk2008,lefever1997}. A single biomass field with a nonlocal competition kernel is enough to produce these structures \cite{fuentes2003,pigolotti2007,clerc2010}, and in a previous work we showed that, when a strong Allee effect provides the local activation, the sign of a single coefficient of the amplitude equations orders the sequence of spots, labyrinths and gaps \cite{dimatz2026}. In all these models the competition acts instantaneously, and the patterns that they produce are stationary.

Not all the vegetation patterns observed in the field are stationary. Clonal plants form rings that expand as the center of the clump dies \cite{bonanomi2014}, a behavior that Cartení \textit{et al.} explained by a negative plant--soil feedback in which the decomposing litter releases compounds that inhibit the growth of the same species \cite{carteni2012}, and extracellular self-DNA is one of the candidate compounds \cite{mazzoleni2015}. The same feedback reproduces patterns in agent-based models \cite{vincenot2017}. Arcs and spirals appear on flat terrain in Bolivia and Morocco, where Tlidi \textit{et al.} interpreted them as stationary structures produced by a curvature instability of localized patches \cite{tlidi2018}, and Pal and Poria obtained spirals from nonlocal and saturating grazing \cite{palporia2023}. Continuous models of biomass and toxicity reproduce rings and spots when they include water \cite{marasco2014,iuorio2021}, but the biomass--toxicity feedback alone does not support stable patterns in the standard reaction--diffusion form \cite{giannino2026}, and the traveling waves and pulses studied in these models appear on sloped terrain or with explicit water dynamics \cite{iuorio2023,consolo2023,carter2024,grifo2025}.

These mechanisms share one ingredient: an inhibition that the vegetation produces and that acts on it with a delay. Fern\'andez-Oto \textit{et al.} made this ingredient explicit for the spirals of \textit{Deyeuxia} grasslands in high-altitude wetlands, which grow on flat terrain next to spots and rings of the same species \cite{fernandezoto2019}. In their model a strong Allee effect makes bare soil stable, and a herbivore population that grows with the local biomass acts as a slow inhibitor, so bare soil becomes an excitable medium in which vegetation propagates as pulses and spirals. Without herbivores their model gives homogeneous vegetation, and the authors pointed to models with nonlocal interactions as a way to describe how the spirals interact with spots and rings.

The effect of delays on population dynamics has a long history, starting with the delayed logistic equation of Hutchinson \cite{hutchinson1948,gopalsamy1992,kuang1993}. When the delayed interaction is also nonlocal, a spatio-temporal kernel couples the two effects \cite{britton1990,gourley2004}. Chen and Shi analyzed the Hopf bifurcation of the uniform state in a logistic model with a nonlocal delay \cite{chen2012}, and Wang and Liu studied Turing--Hopf patterns and their amplitude equations in a single-species model of the same type \cite{wang2022}. In logistic models extinction is an unstable state of the local dynamics, so the population cannot collapse. A strong Allee effect changes this, since extinction is stable and bare soil can recover only through the invasion of its vegetated neighbors.

In the present work we consider the model of Ref.~\cite{dimatz2026} and replace the instantaneous competition by an inhibitor that follows the biomass in a neighborhood with an exponential memory. We show that the memory leaves the stationary patterns and their morphology unchanged, that it destabilizes the uniform state through a Hopf bifurcation at zero wavenumber, and that the saturated patterns lose their stability close to the same threshold. Beyond it, an isolated patch goes extinct in all the cases that we integrate, while in space bare soil becomes an excitable state, in which vegetation propagates as pulses that organize in arcs and spirals. This is the excitable mechanism of Ref.~\cite{fernandezoto2019}, which here needs no additional field: the slow inhibitor is the same nonlocal competition that produces the Turing patterns, and within the model a change of the memory time is enough to take the system from the stationary patterns to the excitable waves. When the memory varies in space, the same model places stationary patterns and spirals side by side, a coexistence like the one observed in Ref.~\cite{fernandezoto2019}. After the model (Sec.~\ref{sec:model}), we analyze the uniform state (Sec.~\ref{sec:homog}) and the local dynamics (Sec.~\ref{sec:local}), present the phase diagram (Sec.~\ref{sec:phase}), explain its onset by the instability of the pattern (Sec.~\ref{sec:pattern}) and its long-memory regime by excitable waves (Sec.~\ref{sec:waves}), compare with a discrete delay (Sec.~\ref{sec:discrete}) and discuss the results (Sec.~\ref{sec:disc}).

\section{Model}\label{sec:model}

We start from the model of Ref.~\cite{dimatz2026} for the biomass density $u(\rr,t)$ of a single species, $\partial_tu=D\nabla^2u+h(u)(1-\bar u)-\beta u$, where $h(u)=u^2/(u+\alpha)$ contains the cooperative (Allee) factor, $\bar u=G*u$ is the nonlocal average of the biomass with a normalized kernel $G$, $\beta$ is the mortality in units of the birth rate and $\alpha$ the half-saturation density of the cooperative factor in units of the carrying capacity. In this model the competitive pressure that a plant feels responds instantaneously to the biomass in its neighborhood. We now assume that the competition acts through an inhibitor $w(\rr,t)$, produced by the vegetation in the neighborhood and lost at a rate $1/\tau$,
\begin{align}
\partial_tu&=D\nabla^2u+F(u,w),\quad F(u,w)=h(u)(1-w)-\beta u,
\label{eq:model}\\
\partial_tw&=\frac{1}{\tau}\big(G*u-w\big).
\label{eq:w}
\end{align}
The solution of Eq.~\eqref{eq:w} is $w(\rr,t)=\int_0^\infty\tau^{-1}e^{-s/\tau}\,\bar u(\rr,t-s)\,ds$, so $w$ is the nonlocal average of the biomass weighted with an exponential memory of mean $\tau$, the weak gamma kernel of the distributed-delay literature \cite{macdonald1978,gourley2004}. In the limit $\tau\to0$ we recover $w=\bar u$ and the model of Ref.~\cite{dimatz2026}. An autotoxic compound released by the litter and degraded in the soil \cite{carteni2012,mazzoleni2015}, a soil pathogen, or a herbivore population that responds to the local abundance of forage, are possible ecological readings of $w$.

Since the inhibitor relaxes to $G*u$, every stationary state of the model without memory is a stationary state of Eqs.~\eqref{eq:model} and \eqref{eq:w} with $w=G*u$, for any $\tau$. The uniform states are the extinction state $u=0$, which is always stable to uniform perturbations, the Allee threshold $u_0^-$ and the vegetated state $u_0=u_0^+$, with $u_0^\pm=\tfrac12[1-\beta\pm\sqrt{(1-\beta)^2-4\alpha\beta}]$, and the patterned states are those of Ref.~\cite{dimatz2026}. The memory then acts only on the stability of these states.

We use the same parameters and kernels as in Ref.~\cite{dimatz2026}. We take $\beta=0.15$ and $D=0.01$, and for the kernel we use the family of $q$-Gaussians, $G\propto[1-(1-q)\kappa r^2]_+^{1/(1-q)}$, which goes from the top-hat ($q\to-\infty$) through compact kernels ($q<1$) and the Gaussian ($q=1$) to power-law tails ($q>1$). We fix the root-mean-square radius of the kernel to one (normalization N1) for $q\le1.3$ and the median radius (normalization N2, marked with an asterisk) for $q=1.4$, $1.6$ and $1.8$, Since the normalization changes at $q=1.4$, the sequence of kernels is not the variation of a single parameter, and we compare trends with $q$ within each normalization. For each kernel we choose $\alpha$ such that the largest growth rate of the uniform state without memory is $\sigma=\max_k\lambda(k)=6\times10^{-3}$. Along this sequence the quadratic coefficient $Q$ of the hexagonal amplitude equations decreases from $0.234$ (top-hat) to $-0.250$ ($q=1.8^*$), and the stationary patterns go from spots ($Q>0$) through labyrinths ($Q\simeq0$) to gaps ($Q<0$) \cite{dimatz2026}. We integrate the equations on a periodic domain of side $L=32$ with $128^2$ points and $\Delta t=0.25$, with the semi-implicit pseudospectral scheme of Ref.~\cite{dimatz2026} extended to the field $w$ (Appendix~\ref{app:num}).

\section{Homogeneous state}\label{sec:homog}

We first consider a small perturbation of the uniform vegetated state, $u=u_0+\phi$, $w=u_0+\psi$, with $(\phi,\psi)\propto e^{i\kk\cdot\rr+\lambda t}$. With $\cA=\partial_uF=\alpha\beta/(u_0+\alpha)>0$, the local activation produced by the Allee effect, and $\cB=\partial_wF=-u_0^2/(u_0+\alpha)<0$, the inhibition, the linearization of Eqs.~\eqref{eq:model} and \eqref{eq:w} gives (Appendix~\ref{app:char})
\begin{equation}
\tau\lambda^2+(1-a_k\tau)\lambda-\lambda_0(k)=0 ,
\label{eq:char}
\end{equation}
where $a_k=\cA-Dk^2$ and $\lambda_0(k)=-Dk^2+\cA+\cB\hat G(k)$ is the growth rate of the model without memory. The two roots of Eq.~\eqref{eq:char} have negative real parts if and only if $\lambda_0(k)<0$ and $1-a_k\tau>0$. Two consequences follow. First, a mode with $\lambda_0(k)>0$ has a positive real root for every $\tau$, and a mode with $\lambda_0(k)=0$ has a zero root, so the Turing threshold, the critical wavenumber and the band of unstable modes do not depend on the memory. Second, a mode that is stable without memory becomes oscillatory unstable when $\tau>1/a_k$. Since diffusion makes $a_k$ largest at $k=0$, the first mode to destabilize is the uniform one, and the Hopf bifurcation occurs at
\begin{equation}
\tau_c=\frac{1}{\cA}=\frac{u_0+\alpha}{\alpha\beta},\qquad \omega_c^2=-\lambda_0(0)\,\cA ,
\label{eq:tauc}
\end{equation}
with $\lambda_0(0)=\cA+\cB<0$. The threshold has a simple meaning: the uniform state oscillates when the memory is longer than the time in which the local activation amplifies a perturbation, so that the inhibitor arrives after the biomass has already grown. The kernel enters $\tau_c$ only through the value of $\alpha$ that places it at the chosen distance from the Turing threshold. Along our sequence of kernels, $\tau_c$ goes from $15.86$ (top-hat) to $9.25$ ($q=1.3$), with periods $2\pi/\omega_c$ between $41$ and $131$. Since we measure time in units of the inverse birth rate, the mean lifetime of a plant is $1/\beta\simeq6.7$, and the threshold in units of this lifetime, $\beta\tau_c=1+u_0/\alpha$, goes from $1.4$ to $2.4$. Since this ratio depends on $\alpha$ and, through $u_0$, on $\beta$, it holds for the parameters that we study.

In our parameter range the uniform state is already unstable to the Turing modes, and the relevant question is what happens to the saturated pattern when $\tau$ crosses $\tau_c$. The uniform mode of Eq.~\eqref{eq:tauc} is the mode that carries the total biomass, which in the pattern is the slaved zero mode of the amplitude equations \cite{dimatz2026}, so we expect the total biomass to oscillate. Before we turn to the patterns, the local dynamics shows what such an oscillation can do to the vegetation.

\section{Local dynamics}\label{sec:local}

\begin{figure}[t]
\includegraphics[width=\columnwidth]{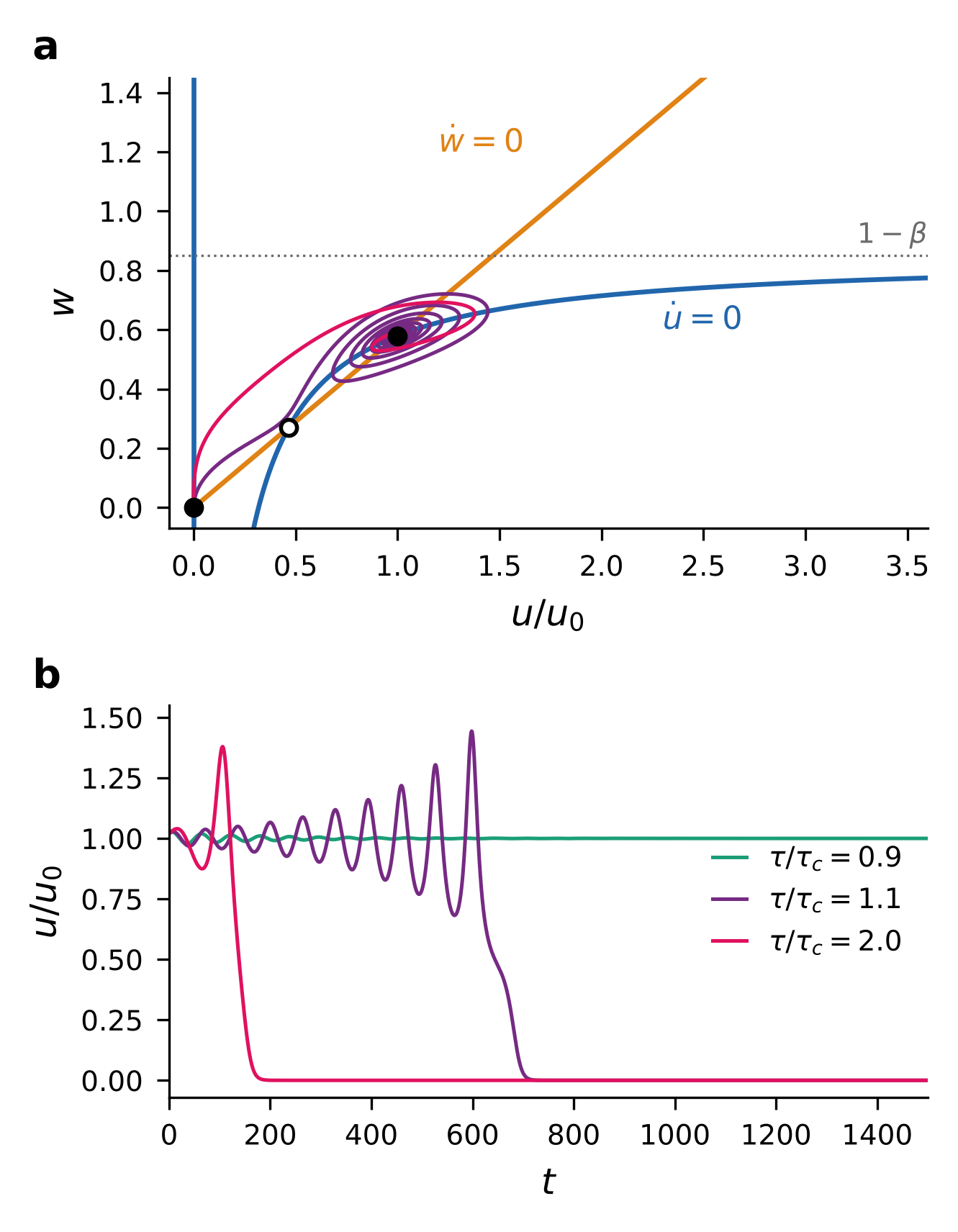}
\caption{Local dynamics with memory for the parameters of the kernel $q=0.5$ ($\alpha=1.045$, $\beta=0.15$, $\tau_c=10.36$). (a) Phase plane $(u,w)$ with the $u$ nullclines ($u=0$ and $w=1-\beta(u+\alpha)/u$, blue) and the $w$ nullcline ($w=u$, orange). Filled circles: extinction and vegetated states; open circle: Allee threshold. Orbits start at $(1.02\,u_0,u_0)$ for $\tau/\tau_c=0.9$ (green), $1.1$ (purple) and $2$ (red). (b) Biomass against time for the same orbits.}
\label{fig:local}
\end{figure}

Without space, Eqs.~\eqref{eq:model} and \eqref{eq:w} reduce to $\dot u=u[u(1-w)/(u+\alpha)-\beta]$ and $\dot w=(u-w)/\tau$. Figure~\ref{fig:local}(a) shows the phase plane. The $u$ nullclines are the line $u=0$ and the curve $w=1-\beta(u+\alpha)/u$, which increases monotonically with $u$ and approaches $1-\beta$, and the $w$ nullcline is $w=u$. The two curves cross at the Allee threshold $u_0^-$ and at the vegetated state $u_0$. It is worth mentioning that the $u$ nullcline has no fold, so the local dynamics is not of the FitzHugh--Nagumo type \cite{fitzhugh1961}, and the excitability that we find in Sec.~\ref{sec:waves} is not a property of an isolated patch. For a fixed value of $w$ the biomass has a single positive fixed point, $u^*(w)=\alpha\beta/(1-\beta-w)$, which is unstable: below it the biomass decays to zero, and above it the biomass grows without bound as long as $w<1-\beta$. The vegetated state exists only because the inhibitor follows the biomass, and it is stable only if it follows it fast enough.

As we can see in Fig.~\ref{fig:local}(b), for $\tau=0.9\,\tau_c$ the biomass relaxes to $u_0$ through damped oscillations. These oscillations exist for $\tau_m<\tau<\tau_c$, where the roots of Eq.~\eqref{eq:char} at $k=0$ are complex, with $\tau_m^{-1}=\cA+2|\lambda_0(0)|+2\sqrt{|\lambda_0(0)|\,[\cA+|\lambda_0(0)|]}$. For $q=0.5$ we obtain $\tau_m=0.16\,\tau_c$, and shorter memories give a monotonic relaxation. For $\tau=1.1\,\tau_c$ the oscillation grows, and in each cycle the biomass overshoots further before the inhibitor catches up. When $w$ exceeds $1-\beta$ the per-capita growth becomes negative for any biomass, and the vegetation goes extinct at $t\simeq720$. For $\tau=2\,\tau_c$ the first overshoot is enough, and extinction occurs at $t\simeq190$. In all the cases that we integrated above $\tau_c$, which start close to $u_0$, the orbit ends at $u=0$, so for these parameters and initial conditions a memory longer than $\tau_c$ is lethal in the absence of space. This is due to the competition of two effects. On the one hand, the memory lets the biomass grow above $u_0$ while the inhibitor still reflects the past. On the other hand, the same memory keeps the inhibitor high after the biomass has fallen, and the strong Allee effect does not allow a depleted population to recover. In a spatial system the vegetated neighbors of a depleted region can recolonize it, and the next sections show that this changes the outcome.

\section{Phase diagram}\label{sec:phase}

\begin{figure*}[t]
\includegraphics[width=\textwidth]{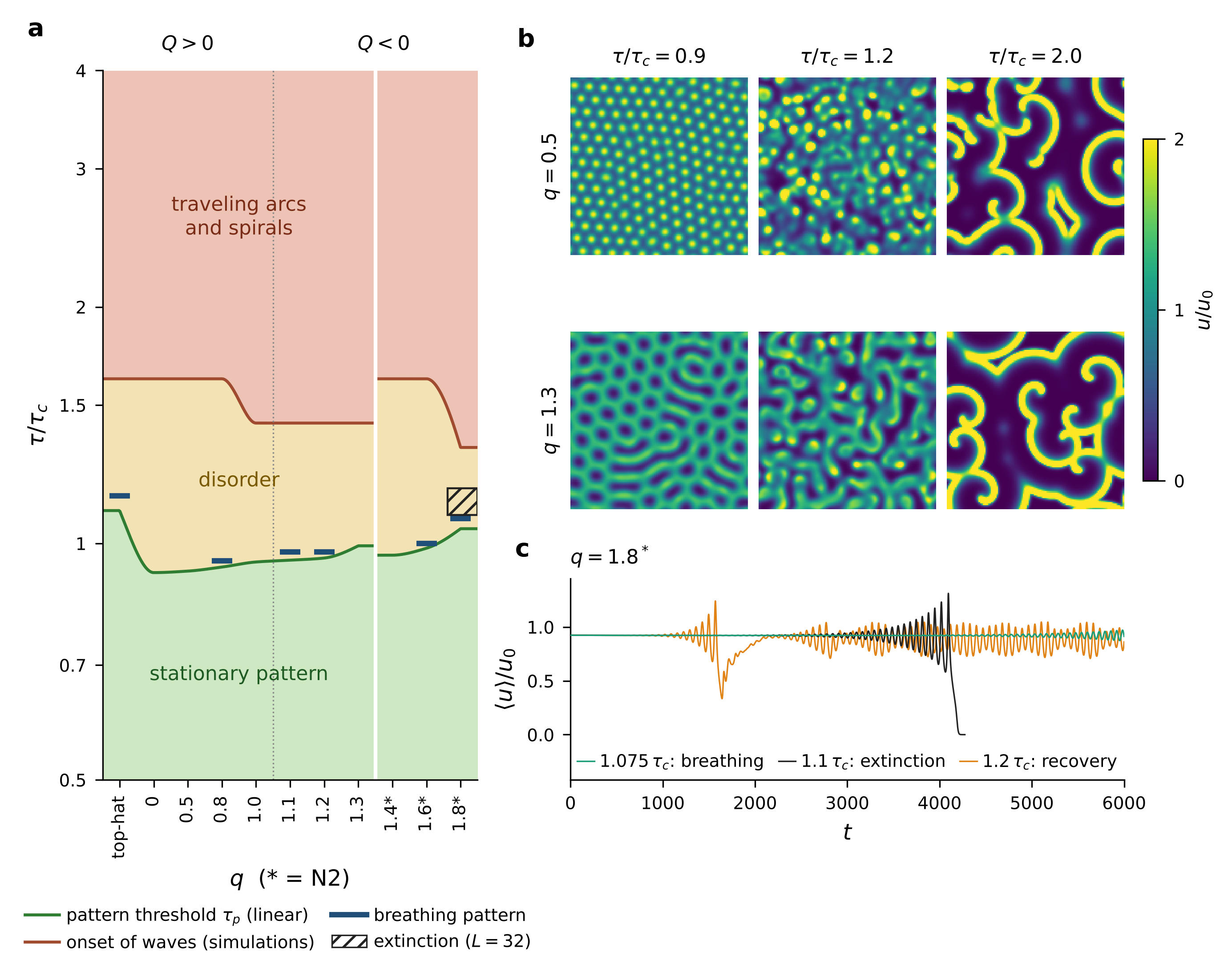}
\caption{Phase diagram of the model with memory. (a) Regimes in the plane $(q,\tau/\tau_c)$ obtained from $242$ simulations ($L=32$, one realization per point). The lower boundary is the linear threshold $\tau_p$ of the saturated pattern (Sec.~\ref{sec:pattern}), which agrees with the simulations within one step of the grid, and the upper boundary is the geometric mean of the last memory without waves and the first one with waves, uncertain by half a step of the coarse grid. We interpolate both boundaries between kernels within each normalization, N1 for $q\le1.3$ and N2 for the kernels marked with an asterisk (white line). Bars: breathing patterns; hatched patch: extinction. $Q>0$ to the left of the dotted line and $Q<0$ to the right. (b) Final biomass fields $u/u_0$ for $q=0.5$ (spots) and $q=1.3$ (gaps) at $\tau/\tau_c=0.9$, $1.2$ and $2$ ($t=3000$, common color scale saturated at $2u_0$). (c) Mean biomass against time for $q=1.8^*$ at $\tau/\tau_c=1.075$ (breathing pattern with a growing amplitude), $1.1$ (crisis and extinction) and $1.2$ (crisis and recovery).}
\label{fig:phase}
\end{figure*}

To follow the saturated patterns we start each simulation from the stationary pattern obtained without memory ($T=4000$ from a perturbed uniform state), add multiplicative noise of amplitude $10^{-3}$, and integrate at a fixed ratio $\tau/\tau_c$. Between $0.9\,\tau_c$ and $1.35\,\tau_c$ we use steps of $0.025$ to $0.05$ and integrate up to $T=6000$, and elsewhere we use a coarser grid and $T=3000$. We classify each final state from the spatial mean $\avg u$, from the correlation of the field with itself one oscillation period earlier, and from the fraction of bare soil, $u<0.05\,u_0$ (Appendix~\ref{app:num}). Figure~\ref{fig:phase}(a) shows the resulting phase diagram in the plane $(q,\tau/\tau_c)$.

For every kernel, the pattern remains stationary up to a value of $\tau$ close to $\tau_c$. As we can see in Fig.~\ref{fig:phase}(b), below this value the memory leaves the spots of $q=0.5$ and the gaps of $q=1.3$ unchanged, in agreement with the fact that the stationary states and the Turing instability do not depend on $\tau$. The onset, however, does not coincide with $\tau_c$. For $0\le q\le0.8$ it lies slightly below, between $0.925\,\tau_c$ and $0.95\,\tau_c$, and for $1\le q\le1.6^*$ between $0.95\,\tau_c$ and $1.025\,\tau_c$, while for the top-hat the pattern stays stationary up to $1.1\,\tau_c$ and for $q=1.8^*$ up to $1.05\,\tau_c$.

Just above the onset the mean biomass oscillates while the pattern keeps its position, and the field returns close to itself after each period of the dominant oscillation. We observe this breathing pattern in six of the eleven kernels, but only in a single point of the grid, and in all the cases its amplitude was still growing at $t=6000$, by a factor between $1.15$ and $5$ in the last $1000$ time units. The growth ends in an abrupt event, which we call a crisis in a descriptive sense since we do not characterize the bifurcation behind it, in which the mean biomass falls, to $0.30\,u_0$ for $q=1.6^*$ and to $0.45\,u_0$ for $q=1.4^*$, the pattern reorganizes, and the oscillation starts again [Fig.~\ref{fig:phase}(c)]. For the other kernels the system goes directly from the stationary pattern to a disordered state, in which spots or labyrinths appear and disappear and the mean biomass fluctuates irregularly [Fig.~\ref{fig:phase}(b), $\tau/\tau_c=1.2$]. When we lower $\tau$ step by step starting from this disordered state, the large oscillation survives for some kernels at memories where the stationary pattern was stable, for instance at $0.925\,\tau_c$ for $q=0.8$ and at $0.95\,\tau_c$ for $q=1.1$, which suggests a narrow hysteresis.

For longer memories the disorder gives way to a state with large regions of bare soil crossed by traveling arcs and spirals of vegetation [Fig.~\ref{fig:phase}(b), $\tau/\tau_c=2$]. This regime starts at $1.35\,\tau_c$ for $q=1.8^*$, at $1.5\,\tau_c$ for $1\le q\le1.3$ and at $1.75\,\tau_c$ for the other kernels, and at $\tau=4\,\tau_c$ bare soil covers between $40\%$ and $54\%$ of the domain. The fronts of this regime travel. The median of $|\partial_tu|/|\nabla u|$ over the steepest points of the field, between the last two snapshots of each run, lies between $0.034$ and $0.074$ in every state of the regime, while its median over the disordered states is $0.018$ (Appendix~\ref{app:num}). In this regime $Q$ no longer controls the morphology, since spots and gaps give rise to the same arcs and spirals.

In contrast with the local dynamics, the vegetation survives in all but two of the $242$ simulations. The two exceptions belong to the kernel with the deepest gaps, $q=1.8^*$, at $1.1\,\tau_c$ and $1.15\,\tau_c$, where a crisis drives the biomass to zero [Fig.~\ref{fig:phase}(c)]. This extinction depends on the size of the domain. With $L=32$ it occurs in four of four realizations at $1.1\,\tau_c$ and in five of seven at $1.125\,\tau_c$ and $1.15\,\tau_c$, while with $L=64$ it occurs in only one of four realizations. A larger domain keeps regions in a different phase of the oscillation, from which the vegetation recolonizes the collapsed ones. This suggests that extended systems undergo local collapses rather than global extinction, a reading that a systematic study of the size dependence would have to confirm.

The regimes do not depend on the choice of the saturated pattern as the initial state. Starting from the uniform state with a multiplicative noise of amplitude $0.05$, for $q=0.5$ and $1.3$ at $1.2\,\tau_c$, $1.5\,\tau_c$ and $2\,\tau_c$ and in three or four realizations at the two longer memories, we reach the regime of Fig.~\ref{fig:phase}(a) with a fraction of bare soil within $0.05$ of the one obtained from the pattern. The only exception is one realization for $q=1.3$ at $2\,\tau_c$ that goes extinct, a coexistence of the waves with extinction to which we return in Sec.~\ref{sec:waves}.

The phase diagram then raises two questions. The first one is what sets the onset of the oscillation, which is close to $\tau_c$ but depends on the kernel. The second one is why the arcs and spirals survive where an isolated patch goes extinct. We address them in the next two sections.

\section{Pattern instability}\label{sec:pattern}

\begin{figure*}[t]
\includegraphics[width=\textwidth]{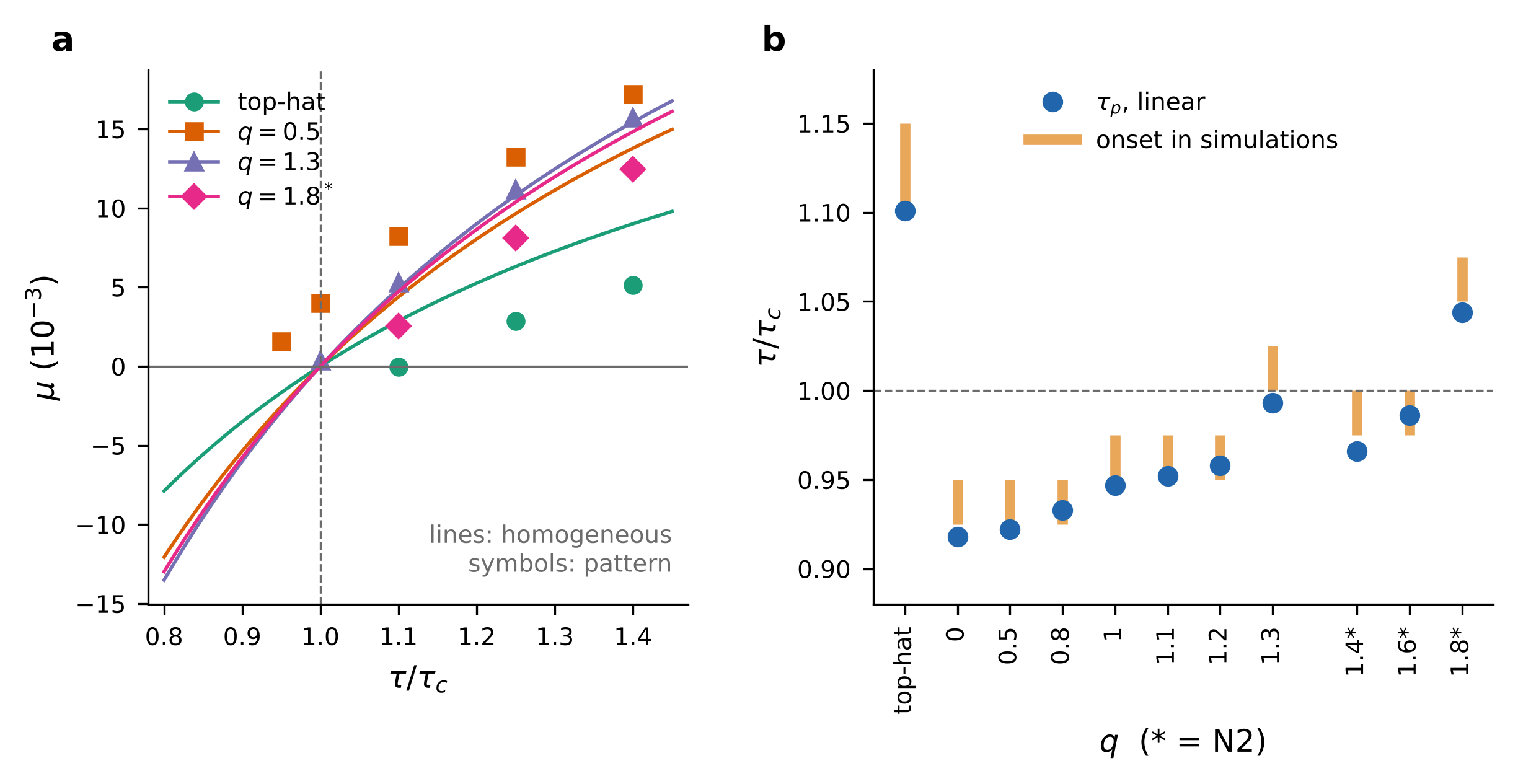}
\caption{Hopf instability of the saturated pattern. (a) Growth rate $\mu$ of the leading oscillatory mode of the pattern (symbols) and of the uniform state (lines, Eq.~\eqref{eq:char} at $k=0$) against $\tau/\tau_c$, for four kernels. (b) Threshold $\tau_p$ of the pattern from the linearization (circles) and interval between the last stationary and the first nonstationary state in the simulations of Fig.~\ref{fig:phase} (bars).}
\label{fig:pattern}
\end{figure*}

The threshold $\tau_c$ refers to the uniform state, while the simulations start from a saturated pattern. To obtain the threshold of the pattern we linearize the same numerical scheme about the stationary pattern of each kernel, including the field $w$, and compute with the Arnoldi method the leading eigenvalues $\mu+i\omega$ of the linear propagator (Appendix~\ref{app:lin}). Figure~\ref{fig:pattern}(a) compares the growth rate of the leading oscillatory mode of the pattern with the growth rate of the uniform Hopf mode, the leading root of Eq.~\eqref{eq:char} at $k=0$.

As we can see, the two growth rates differ by a shift $\delta$ that is almost independent of $\tau$, and the pattern inherits the dependence on the memory of the uniform mode. The oscillatory mode of the pattern is then the uniform Hopf mode modified by the pattern, which adds to its growth rate an amount $\delta$ that depends on the pattern and not on the memory. This shift does not change with the realization of the pattern or with the time used to build the propagator (Appendix~\ref{app:lin}). For the spots of $q=0$ and $q=0.5$ the shift is positive, $\delta\simeq4\times10^{-3}$, so the pattern destabilizes before the uniform state, at $\tau_p\simeq0.92\,\tau_c$. For $q=1.3$ the shift almost vanishes and $\tau_p\simeq0.99\,\tau_c$, while for the top-hat and for $q=1.8^*$ it is negative, $\delta\simeq-2.9\times10^{-3}$ and $-2.2\times10^{-3}$, and the pattern remains stable beyond $\tau_c$, up to $\tau_p\simeq1.10\,\tau_c$ and $1.04\,\tau_c$. Figure~\ref{fig:pattern}(b) shows that $\tau_p$ falls within one step of the grid from the onset observed in the simulations for all the kernels. Since the linearization and the simulations share the discretization and the reference pattern, this agreement checks the consistency between the two procedures, and the tests of Appendix~\ref{app:lin} support the threshold itself. The shift does not follow the sign of $Q$, since the two kernels with the largest $|Q|$, at opposite ends of the sequence, both shift the threshold upward, and we do not have a closed expression for it.

The frequency confirms the identification. The pattern oscillates faster than the uniform mode, with periods $2\pi/\omega$ between $39$ (top-hat) and $83$ ($q=1.3$) at threshold, and the breathing patterns of Fig.~\ref{fig:phase} oscillate with these periods. For the top-hat at $1.15\,\tau_c$ we measure a period of $39.5$ against $39.2$ from the linearization, and for $q=0.8$ at $0.95\,\tau_c$ and $q=1.1$ at $0.975\,\tau_c$ we measure $58$ and $71$ against $60$ and $73$. The onset of the nonstationary dynamics is then the Hopf bifurcation of the pattern, a mode that oscillates the total biomass as the uniform mode does, with a frequency and a threshold that the pattern shifts.

\section{Excitable waves}\label{sec:waves}

The local dynamics of Sec.~\ref{sec:local} shows that bare soil is the only attractor of an isolated patch when $\tau>\tau_c$. In space, bare soil is stable, but a vegetated neighbor can invade it by carrying the biomass above the Allee threshold. Bare soil also has $w=0$, so the invading vegetation finds no inhibition and grows far above $u_0$ before the inhibitor, which follows it with the delay $\tau$, exceeds $1-\beta$ and kills it. Behind the front the inhibitor decays on the time scale $\tau$, and after that time the soil can receive a new front. These are the three ingredients of an excitable medium, a stable rest state, a threshold and a slow recovery \cite{tysonkeener1988,meron1992}, with bare soil as the rest state and the vegetation as the excitation. We use the term in a spatial sense, since the excitation of bare soil comes from the invasion by vegetated neighbors and the local kinetics is not of the FitzHugh--Nagumo type (Sec.~\ref{sec:local}).

\begin{figure*}[t]
\includegraphics[width=\textwidth]{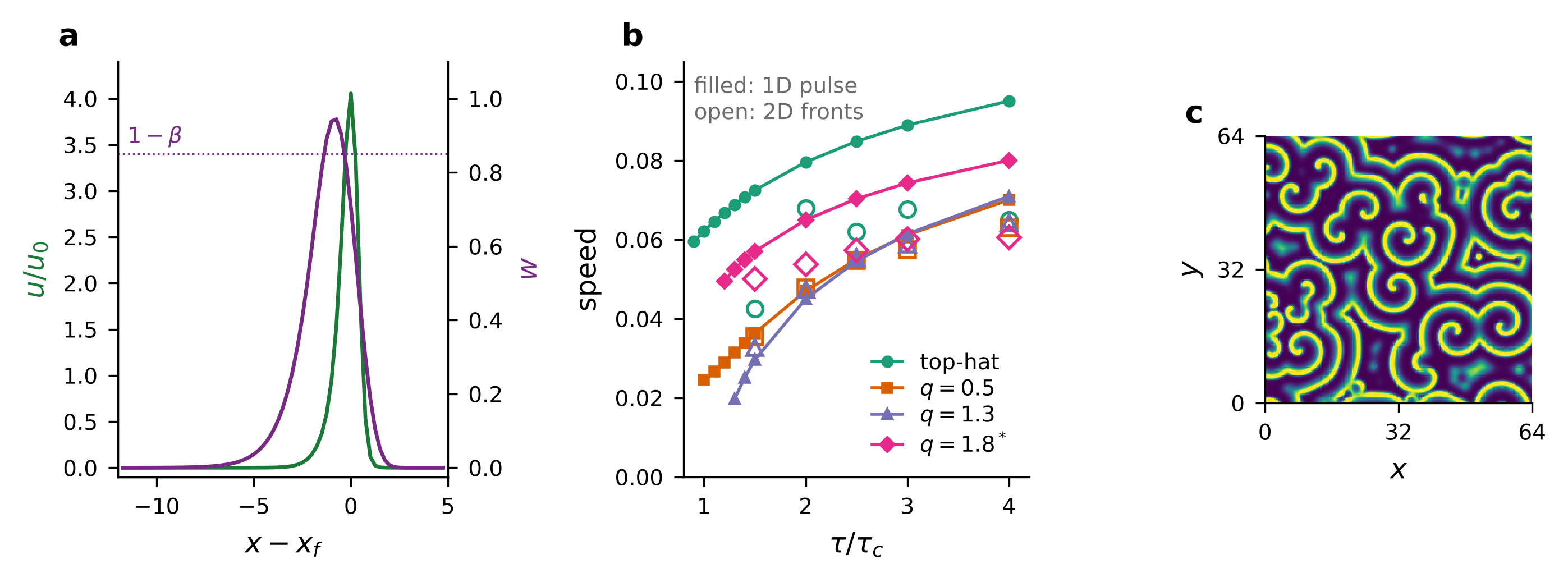}
\caption{Excitable waves. (a) Profile of a planar pulse that invades bare soil, for $q=0.5$ and $\tau=2\,\tau_c$ at $t=2000$: biomass (green, left axis) and inhibitor (purple, right axis) against the distance to the front. The dotted line marks $w=1-\beta$. (b) Speed of the planar pulses against $\tau/\tau_c$ (filled symbols, shown above the threshold at which the front becomes a pulse) and speed of the fronts in the two-dimensional simulations (open symbols). (c) Biomass field for $q=1.3$ at $\tau=1.5\,\tau_c$ and $t=5000$, in a window of side $64$ of a domain of side $128$.}
\label{fig:waves}
\end{figure*}

To test this picture we integrate planar fronts, with the same transform $\hat G(k)$, in a domain of length $400$ that starts as bare soil with a narrow vegetated strip. Figure~\ref{fig:waves}(a) shows the profile for $q=0.5$ at $\tau=2\,\tau_c$. The vegetation moves as a pulse of width close to four interaction lengths, the biomass at its peak reaches $4.0\,u_0$, and the inhibitor rises behind the peak above $1-\beta$, where the vegetation dies. Behind the pulse the soil is bare. For short memories the strip invades the bare soil as a front that leaves a vegetated state behind, while above a threshold the front becomes a pulse. This threshold is $0.9\,\tau_c$ for the top-hat, $\tau_c$ for $q=0.5$, $1.2\,\tau_c$ for $q=1.8^*$ and $1.3\,\tau_c$ for $q=1.3$.

As we can see in Fig.~\ref{fig:waves}(b), the speed of the pulse increases with the memory. For the top-hat it goes from $0.060$ at $0.9\,\tau_c$ to $0.095$ at $4\,\tau_c$, and for the other kernels it reaches $0.070$ to $0.080$ at $4\,\tau_c$. This is due to the overshoot that the memory allows: the longer the inhibitor takes to respond, the higher the biomass at the front, with a peak that grows from $2.1\,u_0$ at $0.5\,\tau_c$ to $14.6\,u_0$ at $4\,\tau_c$ for the top-hat, and a higher biomass pushes the front faster into the bare soil. We do not continue these pulses as traveling solutions or study their linear stability, so we can only state that in every run above the threshold the pulse crosses the domain and keeps its speed over the last part of the run, where we measure it.

In two dimensions the same pulses curve into arcs and spirals [Fig.~\ref{fig:waves}(c)]. To measure the speed of the fronts we compare two snapshots two time units apart and divide the local change of the biomass by its gradient at the fronts (Appendix~\ref{app:num}). The speeds of the two-dimensional fronts agree with those of the planar pulses within $10\%$ for $q=0.5$ and $q=1.3$, for instance $0.048$ against $0.047$ and $0.047$ against $0.045$ at $2\,\tau_c$, and they fall somewhat below them at $4\,\tau_c$, where the fronts are more curved. The arcs and spirals of Fig.~\ref{fig:phase} are then the planar pulses of an excitable medium, curved and broken by the initial pattern. The local biomass at a fixed point oscillates with periods between $65$ and $170$, the time that a front needs to travel a wavelength of the wave train. This is how the vegetation survives where an isolated patch dies: every region goes through the collapse of the local dynamics, but the next front recolonizes it before the soil around it is empty.

Recolonization needs fronts that keep arriving, and this limits the survival. Since bare soil is always stable, the waves coexist with extinction. When we start from twelve vegetated disks placed at random on bare soil, with $w=0$, the vegetation goes extinct in all the eleven runs that we made in the regime of waves, for $q=0.5$ at $2\,\tau_c$ and for $q=1.3$ at $1.5\,\tau_c$ and $2\,\tau_c$, while it survives in the disordered regime. A likely reason is that the pulses emitted by the disks collide and annihilate, as in any excitable medium, so that the waves need self-sustained sources such as the spirals that form when a pattern or a noisy uniform state breaks up.

The picture of Sec.~\ref{sec:local} rests on the unbounded growth of the biomass for a fixed inhibitor, and the pulses could depend on it. To test this we add a local and instantaneous part to the competition, $F=h(u)[1-(1-\epsilon)w-\epsilon u]-\beta u$, which bounds the growth for any $w$ and leaves the uniform states unchanged. The threshold of the uniform state becomes $\tau_c'=1/(\cA-|\cB|\epsilon)$. For $q=0.5$ the planar pulses persist up to $\epsilon=0.3$, the largest value that we tried, but they need longer memories: they appear at $\tau_c'$ for $\epsilon=0.1$, at $1.5\,\tau_c'$ for $\epsilon=0.2$ and at $2\,\tau_c'$ for $\epsilon=0.3$, and their peak at $4\,\tau_c'$ falls from $9.9\,u_0$ without local competition to $9.2$, $5.9$ and $4.4\,u_0$. For $q=1.3$ they appear at $1.5\,\tau_c'$ for $\epsilon=0.1$ and at $2\,\tau_c'$ for $\epsilon=0.2$, while for $\epsilon=0.3$ this kernel no longer produces Turing patterns. In two dimensions all these cases show traveling arcs and spirals at $2\,\tau_c'$ and $3\,\tau_c'$, with bare soil covering between $31\%$ and $49\%$ of the domain, and none of them goes extinct. The local competition then shifts the threshold of the excitable regime, which comes from the delayed inhibition and not from the unbounded growth.

\section{Discrete delay}\label{sec:discrete}

\begin{figure}[t]
\includegraphics[width=\columnwidth]{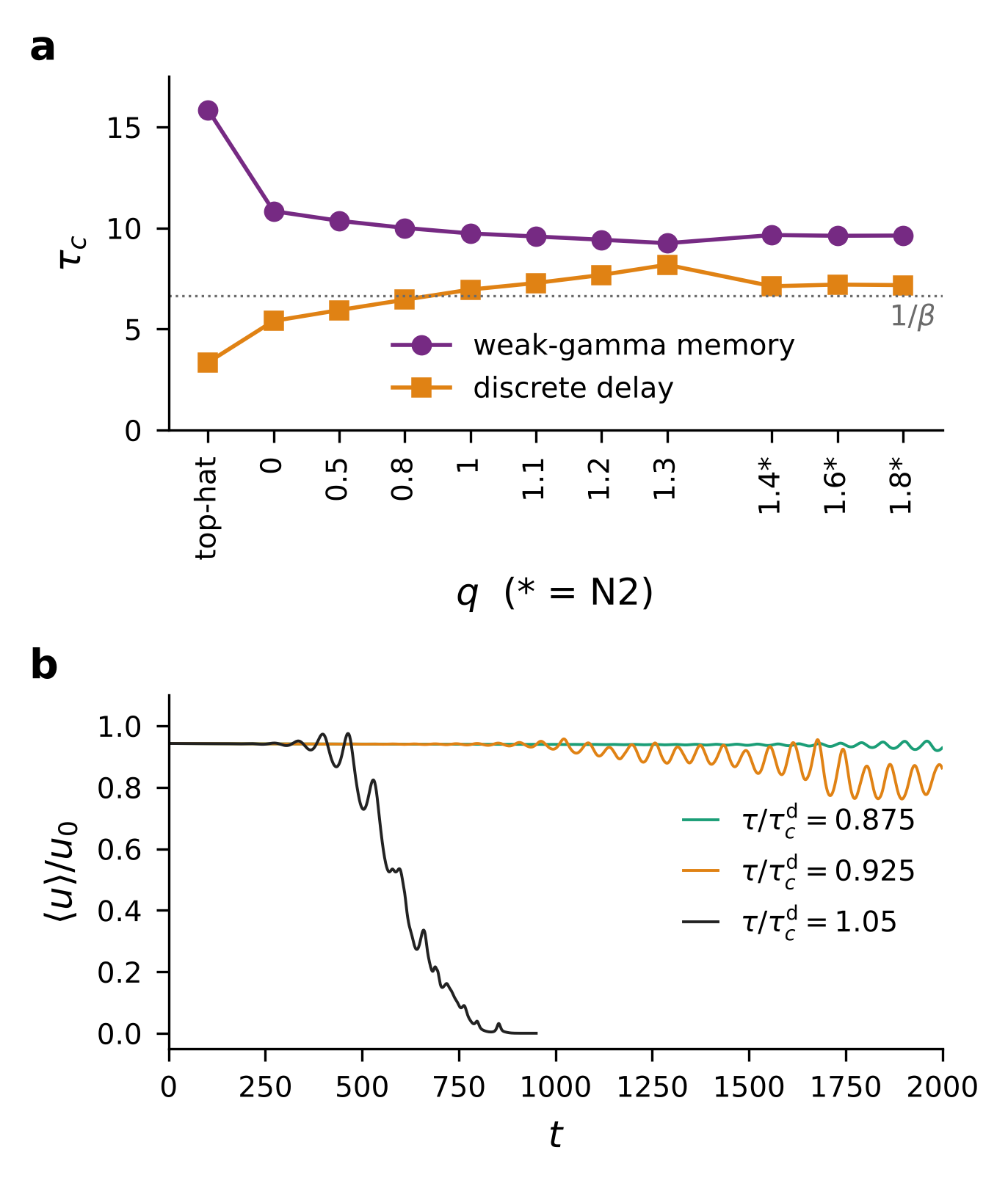}
\caption{Discrete delay. (a) Critical delay of the uniform state for the exponential memory, Eq.~\eqref{eq:tauc}, and for a discrete delay, Eq.~\eqref{eq:taucd}. The dotted line is the mean lifetime $1/\beta$. (b) Mean biomass against time with a discrete delay, for $q=1.3$ starting from the saturated pattern ($L=32$).}
\label{fig:discrete}
\end{figure}

The exponential memory is one choice among many, and the opposite extreme is a discrete delay, in which the inhibition equals the competition at a fixed time in the past, $w(\rr,t)=\bar u(\rr,t-\tau)$. The characteristic equation becomes $\lambda=a_k+\cB\hat G(k)e^{-\lambda\tau}$, and the uniform mode undergoes a Hopf bifurcation at
\begin{equation}
\tau_c^{\rm d}=\frac{\arccos(-\cA/\cB)}{\sqrt{\cB^2-\cA^2}} ,
\label{eq:taucd}
\end{equation}
which is again the first mode to destabilize in all our kernels (Appendix~\ref{app:char}). As we can see in Fig.~\ref{fig:discrete}(a), $\tau_c^{\rm d}$ goes from $3.35$ (top-hat) to $8.18$ ($q=1.3$), shorter than the threshold of the exponential memory and of the order of the mean lifetime $1/\beta$.

The dynamics above the threshold, however, is different. Figure~\ref{fig:discrete}(b) shows that for $q=1.3$ the pattern breathes at $0.925\,\tau_c^{\rm d}$, with the mean biomass oscillating between $0.76\,u_0$ and $0.96\,u_0$, and that at $1.05\,\tau_c^{\rm d}$ the vegetation collapses to bare soil at $t\simeq950$. At longer delays the simulations alternate between bursts that raise the mean biomass to twice $u_0$ and collapses, and at $3\,\tau_c^{\rm d}$ the biomass grows without bound. The difference with the exponential memory lies in what the inhibitor sees. With a discrete delay the inhibitor ignores the present completely, so a vegetated region keeps growing for a time $\tau$ as if it were alone, and the unbounded growth of the local dynamics for $w<1-\beta$ produces either an explosion or a collapse, while with the exponential memory the inhibitor responds at once, although weakly.

To separate the form of the memory from the unbounded growth, we add the local competition of Sec.~\ref{sec:waves} with $\epsilon=0.2$. The threshold for $q=1.3$ becomes $\tau_c^{\rm d\prime}=10.38$, obtained from Eq.~\eqref{eq:taucd} with $\cA-|\cB|\epsilon$ and $(1-\epsilon)\cB$ in place of $\cA$ and $\cB$, and the discrete delay also produces planar pulses that invade bare soil, with speeds $0.054$ at $2\,\tau_c^{\rm d\prime}$ and $0.064$ at $3\,\tau_c^{\rm d\prime}$ and a peak biomass below $9\,u_0$. In two dimensions these waves sustain themselves. When we grow arcs and spirals with the exponential memory at $2\,\tau_c$ and then switch to the discrete delay, the vegetation survives during $1500$ time units with $\epsilon=0.2$, with bare soil covering between $52\%$ and $63\%$ of the domain, while with $\epsilon=0$ it grows without bound within $20$ time units. Starting from the saturated pattern, instead, the vegetation goes extinct by $t=150$ at $1.5$, $2$ and $3\,\tau_c^{\rm d\prime}$, and at $1.05\,\tau_c^{\rm d\prime}$ it survives with the mean biomass oscillating between $0.53\,u_0$ and $0.60\,u_0$. When the growth is bounded, then, both forms of memory support excitable waves, and what changes is the fate of the saturated pattern: with the exponential memory it breaks into waves, while with the discrete delay, which ignores the present, the whole pattern overshoots and collapses before it can do so.

\section{Discussion and conclusions}\label{sec:disc}

We have analyzed a simple vegetation model with a strong Allee effect and nonlocal competition, in which the competition acts through an inhibitor with an exponential memory. The memory does not change the stationary states, the Turing instability or the morphology selected by the quadratic coefficient $Q$, so the stationary spots, labyrinths and gaps of the model without memory survive for memories shorter than a threshold. The uniform state undergoes a Hopf bifurcation at zero wavenumber when the memory exceeds the inverse of the local activation, and the saturated patterns undergo a Hopf bifurcation of their own at a nearby threshold, which we obtained by linearizing the dynamics about the pattern and which predicts the onset and the period of the oscillations in the simulations.

Beyond the threshold, an isolated patch goes extinct in all the cases that we integrated, while in space the system becomes an excitable medium with bare soil as its rest state. The vegetation then survives as pulses that invade the bare soil and die behind themselves, and in two dimensions these pulses form traveling arcs and spirals whose speed is that of the planar pulse. These pulses persist when a local and instantaneous competition bounds the growth of the biomass, which only moves their threshold to longer memories. Between the stationary pattern and the waves we find breathing patterns whose amplitude grows until a crisis, and a disordered state. A discrete delay of comparable length produces instead the collapse of the vegetation or its unbounded growth. With a bounded growth it also supports excitable waves, but the saturated pattern collapses before it breaks into them. These are two particular forms of memory with comparable times, which differ in their whole distribution of response times, so the comparison shows that the form of the memory can change the outcome without isolating which property of the kernel decides it. Within the model, the memory turns the competition that selects a stationary pattern when it acts at once into the inhibition that sustains a propagating excitation when it responds slowly.

These results add a mechanism to those proposed for nonstationary vegetation patterns. The arcs and spirals of the present model move, in contrast with the stationary spirals produced by a curvature instability \cite{tlidi2018}, and they appear on flat terrain and with a single field, in contrast with the traveling structures of the biomass--toxicity models, which appear on sloped terrain or with explicit water dynamics \cite{iuorio2023,consolo2023,carter2024,grifo2025}. The excitable mechanism is the one that Fern\'andez-Oto \textit{et al.} proposed for the spirals of high-altitude wetlands \cite{fernandezoto2019}, a stable bare soil and a slow inhibitor driven by the biomass. In their model the inhibitor is a herbivore population and the vegetation alone does not form patterns, while here the inhibitor is the nonlocal competition itself, so the same model produces stationary spots, labyrinths and gaps for short memories and excitable waves for long ones.

\begin{figure}[t]
\includegraphics[width=\columnwidth]{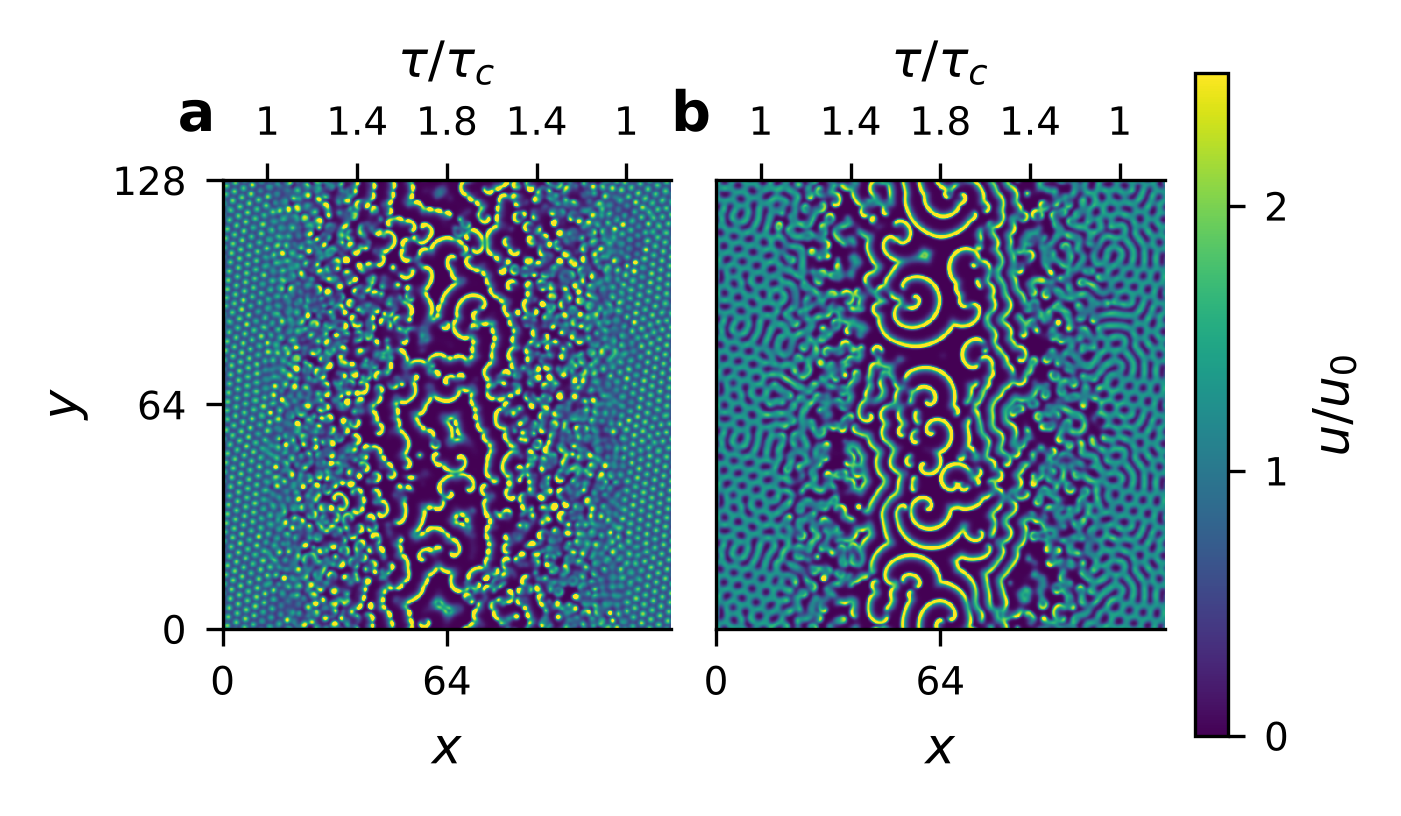}
\caption{Coexistence with a memory that varies in space. Biomass field at $t=4000$ for (a) $q=0.5$ and (b) $q=1.3$, in a domain of side $128$ where $\tau$ depends linearly on $x$, from $0.8\,\tau_c$ at the edges to $1.8\,\tau_c$ at $x=64$ (top axis).}
\label{fig:gradient}
\end{figure}

In the wetlands the spirals coexist with spots and rings \cite{fernandezoto2019}, and the phase diagram of Fig.~\ref{fig:phase} does not show this coexistence. Even where the stationary pattern and the excitable bare soil are both possible, as for the top-hat between $0.9\,\tau_c$ and $\tau_p=1.10\,\tau_c$, a spiral that we seed in bare soil next to the saturated pattern does not survive, since the pattern invades the bare soil, and for memories up to $\tau_c$ the field is stationary in more than $95\%$ of the domain at $t=3000$. The coexistence appears instead when the memory varies in space. Figure~\ref{fig:gradient} shows two simulations in which $\tau$ grows linearly from $0.8\,\tau_c$ at the edges to $1.8\,\tau_c$ at the center of the domain. The stationary pattern occupies the regions of short memory and the arcs and spirals the regions of long memory, with an oscillating pattern without bare soil between them. The boundaries do not drift between $t=1000$ and $t=4000$ and sit at fixed values of the local memory: the pattern starts to oscillate at $0.97\,\tau_c$ for $q=0.5$ and at $1.07\,\tau_c$ for $q=1.3$, somewhat above $\tau_p$, and bare soil appears at about $1.45\,\tau_c$ and $1.3\,\tau_c$. Within this model, then, a smooth variation of the memory is enough to place stationary patterns and spirals side by side on flat terrain, which offers a possible mechanism for the coexistence observed in the wetlands but does not show that it is the one at work there.

A memory that varies in space is a natural assumption for an autotoxic inhibitor, since the time that the compound stays active depends on the soil. Extracellular DNA illustrates such a feedback, since its degradation accelerates with soil moisture and temperature and slows down with the content of organic carbon \cite{sirois2019}. It is worth mentioning that the time scales impose a condition on the inhibitor. Free extracellular DNA degrades within days or weeks \cite{sirois2019}, while for our parameters the threshold $\tau_c$ requires memories of one and a half to two and a half mean lifetimes of the plants, which for perennial species means years. Such a memory requires either the fraction of the compound that the soil stabilizes, which can persist for long times \cite{sirois2019}, or a slower inhibitor, such as a community of soil pathogens or a herbivore population, so the plausibility of the memory has to be assessed for each mechanism. The fungal fairy rings of the Apennine grasslands show in turn that the fronts of a single species take different shapes when the soil changes: rings, arcs and rotors grow in the same grasslands, with arcs on the steeper slopes and rings on flat and moderate ones \cite{allegrezza2022}.

The thresholds of the uniform state are analytical, the threshold of the pattern comes from a numerical linearization about a quasi-stationary pattern, which shares the discretization of the simulations and does not change with the realization of the pattern or the propagation time, and the speed of the two-dimensional fronts agrees with that of the planar pulses. The boundaries between the nonstationary regimes, instead, rest on a single realization per point in a periodic domain of side $32$ interaction lengths and on classification thresholds that we chose, and the coexistence rests on one profile of the memory per kernel. Since the extinction that we observe for $q=1.8^*$ becomes rare in a larger domain, we read these boundaries, and the occurrence of extinction, as properties of finite systems. The waves also coexist with extinction: we reach them from the saturated pattern or from a noisy uniform state, while isolated patches on bare soil go extinct.

The present results suggest some questions for future work. The amplitude equations of the hexagonal triad, extended with the slaved zero mode as a dynamical oscillator, could give the shift of the threshold of the pattern and decide whether its Hopf bifurcation is subcritical, as the narrow hysteresis and the absence of saturated breathing patterns suggest. Larger domains and longer integrations would tell whether the crisis leads to local collapses or to a global extinction in extended systems. Finally, a model with explicit inhibitor kinetics, such as an autotoxic compound that diffuses in the soil, would test whether the excitable regime survives when the memory and the range of the inhibition come from the same physical process.


\appendix
\section{Characteristic equations}\label{app:char}

We linearize Eqs.~\eqref{eq:model} and \eqref{eq:w} about $(u_0,u_0)$, with $\partial_uF=h'(u_0)(1-u_0)-\beta=\cA$ and $\partial_wF=-h(u_0)=\cB$, where we use $\beta=u_0(1-u_0)/(u_0+\alpha)$ \cite{dimatz2026}. For a mode $e^{i\kk\cdot\rr+\lambda t}$ we obtain $\lambda\phi=(\cA-Dk^2)\phi+\cB\psi$ and $\lambda\psi=[\hat G(k)\phi-\psi]/\tau$. The second equation gives $\psi=\hat G(k)\phi/(1+\lambda\tau)$, and the first one becomes $(\lambda-a_k)(1+\lambda\tau)=\cB\hat G(k)$, which is Eq.~\eqref{eq:char}. For a quadratic $\tau\lambda^2+b\lambda+c=0$ with $\tau>0$, both roots have negative real parts if and only if $b>0$ and $c>0$. With $b=1-a_k\tau$ and $c=-\lambda_0(k)$ we obtain the conditions of Sec.~\ref{sec:homog}. At $b=0$ the roots are $\pm i\omega$ with $\omega^2=c/\tau=-\lambda_0(k)a_k$, which gives Eq.~\eqref{eq:tauc} at $k=0$.

For the discrete delay, $w(t)=\bar u(t-\tau)$, the same linearization gives $\lambda=a_k+b_ke^{-\lambda\tau}$, with $b_k=\cB\hat G(k)$. Setting $\lambda=i\omega$ and separating real and imaginary parts, $a_k+b_k\cos\omega\tau=0$ and $\omega+b_k\sin\omega\tau=0$, so a Hopf bifurcation requires $b_k<0$ and $|b_k|>|a_k|$, with $\omega_k=\sqrt{b_k^2-a_k^2}$ and $\tau_k=\arccos(-a_k/b_k)/\omega_k$ \cite{ruan2003}. We evaluated $\tau_k$ on a grid of wavenumbers for every kernel and found its minimum at $k=0$, which gives Eq.~\eqref{eq:taucd}.

\section{Pattern linearization}\label{app:lin}

For each kernel we take the saturated pattern $u_p(\rr)$ obtained without memory, with $w_p=G*u_p$, and linearize one step of the numerical scheme of Appendix~\ref{app:num} about it. The perturbations obey
\begin{align}
\delta\hat u^{n+1}&=\frac{\delta\hat u^n+\Delta t\,\widehat{[A\,\delta u^n+B\,\delta w^n]}}{1+\Delta t\,Dk^2},\nonumber\\
\delta w^{n+1}&=\delta w^n+\frac{\Delta t}{\tau}\big(G*\delta u^n-\delta w^n\big),
\end{align}
with $A(\rr)=h'(u_p)(1-w_p)-\beta$ and $B(\rr)=-h(u_p)$. We compose these steps over a time $T_p=10$ to obtain the propagator, and compute its ten eigenvalues $\rho$ of largest modulus with the implicitly restarted Arnoldi method, acting on vectors of $2\times128^2$ components. The growth rates are $\mu+i\omega=\ln\rho/T_p$. The spectrum contains a band of nearly degenerate oscillatory modes, and we report the one with the largest $\mu$.

The patterns that come out of the simulations are not exactly stationary, since slow rearrangements of defects remain, with a mean residual of order $10^{-4}$ relative to $u_0$. A Newton--Krylov refinement does not converge, because of the neutral translation modes and these slow modes. The slow modes appear in the spectrum as real eigenvalues with $\mu\simeq2\times10^{-3}$, independent of $\tau$, which below $0.95\,\tau_c$ hide the oscillatory band among the ten leading eigenvalues. For this reason we obtain $\tau_p$ from the root of $\mu_0(\tau)+\delta$, where $\mu_0$ is the growth rate of the uniform mode and $\delta$ the shift measured at the computed value of $\tau$ closest to the root. Since $\delta$ changes by less than $10^{-3}$ over the range of $\tau$ in Fig.~\ref{fig:pattern}(a), this extrapolation changes $\tau_p$ by less than the step of the simulation grid.

Because the reference pattern is only quasi-stationary, the spectrum could depend on the configuration and on the propagation time $T_p$. To test this we repeated the computation at $\tau=\tau_c$ for $q=0.5$ and $1.3$ with two more patterns, each grown from its own perturbed uniform state, and for the original pattern with $T_p=5$ and $20$. The three values of $T_p$ give the same $\delta$ to four digits. Over the three patterns, $\delta$ lies between $3.89\times10^{-3}$ and $4.02\times10^{-3}$ for $q=0.5$, with $\tau_p$ between $0.923\,\tau_c$ and $0.926\,\tau_c$, and between $1.9\times10^{-4}$ and $4.0\times10^{-4}$ for $q=1.3$, with $\tau_p$ between $0.993\,\tau_c$ and $0.997\,\tau_c$. The periods of the leading mode differ by less than $3\%$. The slow rearrangements of the reference pattern then change $\tau_p$ by less than $0.005\,\tau_c$, well below the step of the simulation grid.

\section{Numerical methods}\label{app:num}

We integrate Eqs.~\eqref{eq:model} and \eqref{eq:w} with the scheme of Ref.~\cite{dimatz2026}, $\hat u^{n+1}=(\hat u^n+\Delta t\,\hat F^n)/(1+\Delta t\,Dk^2)$, where $F^n=F(u^n,w^n)$, and update the inhibitor explicitly, $w^{n+1}=w^n+\Delta t(\bar u^n-w^n)/\tau$, with $\bar u^n$ computed by FFT with the analytical $\hat G(k)$. The time step $\Delta t=0.25$ is small compared with $\tau\ge4.6$. For the discrete delay we store $\bar u$ in a circular buffer and round the delay to the nearest multiple of $\Delta t$. For $q=1.3$, a linear interpolation between the two neighboring steps, with $\Delta t=0.25$ and with $\Delta t=0.125$, gives the same outcome as the rounding at $0.925\,\tau_c^{\rm d}$ and $1.05\,\tau_c^{\rm d}$: the pattern breathes, with the mean biomass between $0.69\,u_0$ and $0.91\,u_0$ against $0.75\,u_0$ and $0.95\,u_0$ with the rounding, and the vegetation collapses at times between $925$ and $1030$. We clip $u\ge0$ as in Ref.~\cite{dimatz2026}.

We classify each state with three quantities computed over the last part of the run: the range of $\avg u/u_0$ over the last $1000$ time units, the smallest correlation coefficient between the field at times separated by the period $2\pi/\omega$ of the Hopf mode of the pattern, computed over the last $300$ time units, and the fraction of bare soil, $u<0.05\,u_0$. A state is stationary if the correlation exceeds $0.95$, the bare fraction is below $0.15$ and the range of $\avg u/u_0$ is below $10^{-3}$, and it is a breathing pattern if, with the same correlation and bare fraction, the range is larger and the dominant period of $\avg u$ lies within $30\%$ of $2\pi/\omega$. Among the remaining states, a bare fraction above $0.15$ defines the wave regime and a smaller one the disordered regime. To check that the states of the wave regime propagate, we compute the median of $|\partial_tu|/|\nabla u|$ over the $5\%$ of points with the largest gradient, from the last two snapshots of each run, separated by $10$ time units. In the wave regime this median lies between $0.77$ and $1.25$ times the speed of the planar pulses of Sec.~\ref{sec:waves}, where we computed both. Runs in which the field vanishes are extinctions. The robustness tests of Sec.~\ref{sec:phase} use four additional realizations with $L=32$ (three at $1.125\,\tau_c$) and two with $L=64$ and $256^2$ points, each from its own saturated pattern.

For the planar pulses we integrate the one-dimensional version of the equations with the same $\hat G(k)$, which describes solutions that depend on one coordinate in two dimensions, in a periodic domain of length $400$ with $1600$ points. The initial condition is $u=1.2\,u_0$ in a strip of width $6$, $u=0$ elsewhere, and $w=0$. We locate the front at the outermost point with $u>0.5\,u_0$, fit its position linearly in time over the last $60\%$ of the run, and classify the solution as a pulse when the biomass at the initial strip returns to zero. In the two-dimensional simulations we estimate the front speed as the median of $|\partial_tu|/|\nabla u|$ over the $5\%$ of points with the largest gradient, from two snapshots two time units apart, and the local period from the dominant frequency of the biomass at sixteen fixed points during the last $1500$ time units.

For the tests of the initial state in Secs.~\ref{sec:phase} and \ref{sec:waves} we start either from the uniform state with a multiplicative noise of amplitude $0.05$ and $w$ equal to its mean, or from twelve disks of radius between $1$ and $3$ with $u=1.2\,u_0$, placed at random on bare soil with $w=0$. For the discrete delay with local competition we use the same buffer, and for the runs that start from waves we integrate $1000$ time units with the exponential memory at $2\,\tau_c$ and fill the buffer with the last values of $\bar u$ before switching to the discrete delay. The planar pulses with a discrete delay start from bare soil with an empty history, $\bar u=0$ in the buffer.

For the spiral test of Sec.~\ref{sec:disc} we use a domain of side $64$ with $256^2$ points, the saturated top-hat pattern in one half and bare soil in the other, where we place a strip with $u=1.5\,u_0$, of width $2.5$ and half the length of the domain, and a strip with $w=0.95$ and width $6$ behind it, so that the free ends of the wave curl into a pair of spirals. For the simulations with a gradient of memory we use a domain of side $128$ with $512^2$ points, start from the saturated pattern with noise of amplitude $10^{-3}$ and integrate up to $T=4000$. A point is stationary when the standard deviation of $u$ over the last $600$ time units is below $0.1\,u_0$. We place the boundary of the stationary pattern where the fraction of nonstationary points in a column of constant $x$ crosses $0.5$, and the boundary of the wave region where the bare fraction in a column exceeds $0.1$.


\end{document}